\documentclass[10pt]{article}

\usepackage[T1]{fontenc}
\usepackage{lmodern}
\usepackage{microtype}

\usepackage[LGRgreek,frenchmath]{mathastext}
\usepackage[mathscr]{eucal}
\usepackage[sans]{dsfont}
\usepackage{bbold}
\usepackage{bbm}
\usepackage{graphicx}
\usepackage{mdwlist}
\usepackage{natbib}
\setcitestyle{authoryear}
\usepackage[dvipsnames]{xcolor}
\usepackage[plainpages=false, pdfpagelabels, backref=page]{hyperref}
  \hypersetup{
    colorlinks = true,
    citecolor  = RoyalBlue,
    linkcolor  = RubineRed,
    urlcolor   = MidnightBlue
  }
\usepackage[paperwidth=8.5in,paperheight=11.00in,top=1.00in,bottom=1.00in,
            left=0.75in,right=0.75in]{geometry}
\usepackage{mathtools}
\mathtoolsset{showonlyrefs=true}
\usepackage{amsmath}
\usepackage{amssymb}
\usepackage{amsfonts}
\usepackage{amsthm}
\allowdisplaybreaks
\newtheoremstyle{plain}
  {}{}{\itshape}{}{\mdseries\scshape}{.}{ }
  {\thmname{#1}\thmnumber{ #2}\ifx#3\empty\else\ (#3)\fi}
\theoremstyle{plain}
\newtheorem{theorem}{\underline{Theorem}}

\newtheorem{proposition}[theorem]{\underline{Proposition}}

\newtheoremstyle{definition}
  {}{}{}{}{\mdseries\scshape}{.}{ }
  {\thmname{#1}\thmnumber{ #2}\ifx#3\empty\else\ (#3)\fi}
\theoremstyle{definition}

\newtheorem{remark}[theorem]{\underline{Remark}}

\usepackage{sectsty}
\allsectionsfont{\mdseries\scshape}

\newcommand{\<}{\langle}
\renewcommand{\>}{\rangle}

\renewcommand{\[}{\left[}

\newcommand\Eb{\mathds{E}}

\newcommand\Pb{\mathds{P}}

\newcommand\Rb{\mathds{R}}

\newcommand\Fc{\mathscr{F}}
\newcommand\Gc{\mathscr{G}}

\newcommand\Om{\Omega}
\newcommand\sig{\sigma}

\newcommand\lam{\lambda}
\newcommand\gam{\gamma}

\newcommand\del{\delta}
\newcommand\Del{\Delta}

\newcommand\Nh{\widehat{N}^{\gam^*}}
\newcommand\Dh{\widehat{D}^{\gam^*}}
\newcommand\Zh{\widehat{Z}^{\gam^*}}

\renewcommand\d{\partial}

\newcommand\dd{\mathrm{d}}
\newcommand\ee{\mathrm{e}}

\usepackage{pdfrender}
\newcommand{\heavytext}[1]{\textpdfrender{
  TextRenderingMode=FillStroke,
  LineWidth=.3pt,
}{#1}}

\begin{document}

\title{Optimal Minting and Redemption of the Ethena Yield-Bearing Stablecoin}

\author{
Matthew Lorig
\thanks{Department of Applied Mathematics, University of Washington.
\heavytext{e-mail}: \url{mlorig@uw.edu}}
}

\date{This version: \today}

\maketitle

\begin{abstract}
We extend the stochastic control framework of \citet{lorig2026ethena} for the
Ethena delta-neutral yield-generating strategy along two directions.
First, we introduce a \textit{crowding effect}: as the protocol's position size
$N_t^\gam$ grows, its own order flow compresses the perpetual-spot basis
$D_t^\gam$, reducing the equilibrium funding rate toward which the basis
mean-reverts.
This is modeled by replacing the constant long-run basis level $m$ with the
endogenous level $m - \beta N_t^\gam$, where $\beta > 0$ is a crowding
parameter.
Second, we incorporate the protocol's operational obligation to remain
\textit{fully invested} in response to continuous investor minting and
redemption of its stablecoin USDe.
The target position $Z_t^\gam$ --- the number of stETH units needed to fully deploy
investor collateral --- evolves as a diffusion driven by the current basis
level, $\dd Z_t^\gam = (\nu + \del D_t^\gam)\,\dd t + \sig\,\dd B_t$, capturing
a constant organic inflow $\nu \geq 0$ together with the empirical tendency
for investors to mint (redeem) USDe when funding rates are high (low).
The three-dimensional state $(D_t^\gam, N_t^\gam, Z_t^\gam)$ yields a
linear-quadratic control problem whose value function is solved explicitly via
a ten-coefficient quadratic ansatz for the Hamilton--Jacobi--Bellman equation.
The optimal trading rate $\gam_t^*$ is linear in the state, decomposing into
four additive terms: a baseline term, a basis-chasing term, an inventory brake,
and a target-tracking term.
The crowding parameter $\beta$ enters all four feedback coefficients and
induces a natural capacity limit on the protocol's equilibrium position size.
\end{abstract}

\noindent
\heavytext{Keywords}: stochastic control, Hamilton--Jacobi--Bellman
equation, optimal execution, minting, redemption, tracking, crowding,
Ethena, perpetual futures, price impact, Ornstein--Uhlenbeck process.

%-----------------------------------------------------------------------------------
%       SECTION 1:  Introduction
%-----------------------------------------------------------------------------------

\section{Introduction}
\label{sec:intro}
The Ethena protocol \citep{ethena2024} issues a dollar-pegged stablecoin,
USDe, whose yield was initially generated by a delta-neutral strategy
\citep{theblock2024funding,ethena2026basis}.
Under this strategy, investor deposits are used to purchase staked Ethereum (stETH) while an equal
notional short position in ETH perpetual futures is maintained simultaneously.
Because the long stETH position and the short perpetual position respond
identically to movements in the ETH spot price, the combined book is
market-neutral in ETH, yet earns two streams of carry: staking rewards on the
stETH leg, and funding-rate payments from perpetual futures traders who are
long ETH.
The funding mechanism of perpetual contracts requires long holders to make
periodic cash payments to short holders when the perpetual price exceeds the
spot price; as the short leg of the trade, Ethena receives these payments.
Ethena has since broadened its yield-generating strategies beyond this basis
trade \citep{ethena2024}; the present paper, like \citet{lorig2026ethena},
focuses on the basis trade.
\\[0.5em]
The Ethena protocol has grown remarkably quickly since USDe launched in
February 2024.
Within four months of launch, the USDe supply passed \$3 billion, making it
the fourth-largest stablecoin, a milestone its founder claimed had been reached
faster than by any other USD asset in history \citep{theblock2024usde}.
In August 2025 USDe became the third-largest stablecoin behind only
Tether's USDT and Circle's USDC, with a market capitalization of about
\$9.3 billion \citep{theblock2025usde}.
As of December 30, 2026, USDe carries a market capitalization of
approximately \$4.8 billion, ranking it among the twenty largest
cryptocurrencies overall \citep{coingecko2026usde}.
\\[0.5em]
\citet{lorig2026ethena} formulated and solved stochastic control problems for
the optimal management of Ethena's delta-neutral carry strategy.
The price impact model used there --- in which trading activity exerts both a
temporary and a permanent effect on the perpetual-spot basis --- follows the
framework of \citet{almgren2001optimal}.
Modeling the basis $D_t^\gam := P_t^\gam - S_t^\gam$ --- the difference
between the perpetual price $P_t^\gam$ and the stETH spot price $S_t^\gam$
--- as a controlled Ornstein--Uhlenbeck process, that paper derives explicit
optimal feedback policies under both an infinite-horizon discounted objective
and a finite-horizon objective with a terminal liquidation cost.
In both cases the optimal control is linear in the state $(D_t^\gam,
N_t^\gam)$, where the position $N_t^\gam$ is simultaneously the number of
stETH held and the number of short ETH perpetuals.
The present paper builds directly on that framework, extending it in two
directions.
\\[0.5em]
\heavytext{Crowding effect.}
In \citet{lorig2026ethena} the long-run basis level $m$ to which $D_t^\gam$
mean-reverts is a fixed constant.
This is a reasonable first approximation but ignores a structural feature of
the perpetual futures market: absent Ethena, there are more long positions than
short, so the perpetual trades at a premium to spot and longs pay shorts a
positive funding rate.
As the protocol accumulates a large short position (large $N_t^\gam$), it adds
shorts to a market that is already net long, compressing the basis.
If the protocol grows large enough that the number of shorts exceeds the number
of longs, the perpetual trades below spot and the funding rate turns negative,
with shorts paying longs --- a direct cost to Ethena.
We capture this \textit{crowding effect} by replacing the constant $m$ with the
endogenous level $m - \beta N_t^\gam$, where $\beta > 0$ measures the
sensitivity of the equilibrium basis to the protocol's position size.
This modification keeps the state dynamics linear and the control problem
exactly solvable.
\\[0.5em]
\heavytext{Tracking obligation.}
\citet{lorig2026ethena} treats the protocol's position size as freely chosen
subject only to carry incentives and price impact costs.
In practice, the protocol faces an additional constraint: it must remain
\textit{fully invested} at all times.
When an investor deposits $\Del$ dollars of collateral and mints $\Del$ units
of USDe, the protocol is obligated to deploy that capital by purchasing
approximately $\Del/S_t^\gam$ units of stETH and shorting an equal notional
amount of the ETH perpetual.
Conversely, when an investor redeems USDe for collateral, the protocol must
liquidate the corresponding positions.
Because such flows arrive continuously and unpredictably, the protocol faces a
dynamic \textit{tracking problem}: its actual position $N_t^\gam$ must track a
stochastically evolving \textit{target position} $Z_t^\gam$ driven by investor
flows.
\\[0.5em]
The target position $Z_t^\gam = Y_t^\gam / S_t^\gam$, where $Y_t^\gam$ is the total
outstanding USDe supply, is publicly observable in real time from on-chain
data.
Its evolution is driven by the net flow of investor deposits and redemptions.
Since investors are attracted to Ethena precisely when the funding rate is
high, we model the drift of $Z_t^\gam$ as a constant organic inflow plus a
basis-sensitive component:
\begin{align*}
\dd Z_t^\gam = (\nu + \del\,D_t^\gam)\,\dd t + \sig\,\dd B_t, \qquad \nu \geq 0,\; \del > 0,
\end{align*}
where $B$ is a Brownian motion (possibly correlated with the basis noise $W$),
$\nu \geq 0$ is a background inflow rate independent of market conditions,
and $\sig > 0$ captures the unpredictability of flow timing.
When $D_t^\gam > 0$ (longs pay shorts, Ethena earns funding), the drift is
amplified and the protocol grows faster; when $D_t^\gam < 0$ (funding turns negative),
the basis-sensitive component turns negative and partially offsets the background inflow.
This specification is consistent with the crowding story: large $N_t^\gam$
compresses $D_t^\gam$ via the $-\beta N_t^\gam$ term in the basis drift, which
in turn reduces inflows and eventually triggers outflows, providing a natural
self-limiting mechanism on protocol growth.
\\[0.5em]
\heavytext{Main result.}
The main contribution of this paper is an explicit solution for the value
function and optimal control of the resulting three-dimensional stochastic
control problem with state $(D_t^\gam, N_t^\gam, Z_t^\gam)$.
The optimal trading rate $\gam_t^*$ decomposes as
\begin{align*}
\gam_t^*
  = \underbrace{\gam_0}_{\text{baseline}}
  + \underbrace{\gam_D D_t^{\gam^*}}_{\text{basis chasing}}
  + \underbrace{\gam_N N_t^{\gam^*}}_{\text{inventory brake}}
  + \underbrace{\gam_Z Z_t^{\gam^*}}_{\text{target tracking}},
\end{align*}
where the coefficients $\gam_0$, $\gam_D$, $\gam_N$, and $\gam_Z$ are
determined explicitly below.
The crowding parameter $\beta$ modifies all four feedback coefficients: it
enters the quadratic block of the HJB cascade (Block~I) through the
modified basis drift and the wealth dynamics, and propagates to the remaining blocks.
In particular, the natural capacity limit of the protocol --- the equilibrium
position size at which the expected funding income is exhausted --- is finite
for any $\beta > 0$ and grows without bound as $\beta \to 0$, recovering the
uncrowded model of \citet{lorig2026ethena} in the limit.
\\[0.5em]
The rest of this paper is organized as follows.
Section~\ref{sec:model} presents the model dynamics and states the tracking
control problem.
Section~\ref{sec:solution} derives the explicit solution via a quadratic ansatz
for the HJB equation.
Section~\ref{sec:discussion} discusses economic implications.
Numerical experiments are presented in Section~\ref{sec:numerical}.
Concluding remarks are offered in Section~\ref{sec:conclusion}.

%-----------------------------------------------------------------------------------
%       SECTION 2:  Model
%-----------------------------------------------------------------------------------

\section{Model}
\label{sec:model}

We adopt the notation and dynamics of \citet{lorig2026ethena} throughout,
with two modifications described below.
Let $(\Om, \Fc, \{\Fc_t\}_{t\geq0}, \Pb)$ be a filtered probability space
satisfying the usual conditions.
Let $W = \{W_t\}_{t\geq0}$ and $B = \{B_t\}_{t\geq0}$ be standard Brownian
motions with $\dd \< W, B \>_t = \eta\,\dd t$ for a constant $\eta \in (-1,1)$.
\\[0.5em]
The Ethena protocol controls $\gam_t = \dd N_t^\gam/\dd t$, the
\textit{trading rate} --- the rate at which it simultaneously buys stETH and
shorts the ETH perpetual.
The \textit{position size} $N_t^\gam$ (the number of stETH units held, equal
to the notional size of the short perpetual position) evolves as
\begin{align}
\dd N_t^\gam &= \gam_t\,\dd t.
\label{eq:dN}
\end{align}
%\\[0.5em]
The \textit{basis} $D_t^\gam := P_t^\gam - S_t^\gam$ (perpetual price minus
stETH spot price) evolves as a controlled Ornstein--Uhlenbeck process.
Following \citet{lorig2026ethena}, Equations~(1)--(3), trading at rate
$\gam_t$ exerts a permanent price impact of $-\mu\gam_t$ on the basis drift.
We additionally incorporate a \textit{crowding effect}: the long-run level to
which $D_t^\gam$ mean-reverts is $m - \beta N_t^\gam$ rather than the
constant $m$, reflecting the fact that a larger short position by the protocol
compresses the equilibrium funding rate.
The basis dynamics are therefore
\begin{align}
\dd D_t^\gam
  &= \Big[-\kappa\big(D_t^\gam - m + \beta N_t^\gam\big) - \mu\gam_t\Big]\dd t
     + c\,\dd W_t,
\label{eq:dD}
\end{align}
where $\kappa > 0$ is the basis mean-reversion speed, $m > 0$ is the
uncrowded long-run basis level, $\beta > 0$ is the crowding parameter,
$c > 0$ is the basis volatility, and $\mu > 0$ is the permanent price impact
coefficient.
When $\beta = 0$, \eqref{eq:dD} reduces to the basis dynamics of
\citet{lorig2026ethena}.
\\[0.5em]
Let $Y_t^\gam$ denote the total outstanding USDe supply at time $t$, measured in
dollars.
The \textit{target position} $Z_t^\gam$ is the number of stETH units the protocol
should hold to be fully invested:
\begin{align}
Z_t^\gam := \frac{Y_t^\gam}{S_t^\gam},
\label{eq:Z-def}
\end{align}
where $S_t^\gam$ is the mid-market stETH spot price.
Both $Y_t^\gam$ and $S_t^\gam$ are observable in real time: $Y_t^\gam$ is the on-chain
USDe token supply and $S_t^\gam$ is the publicly quoted stETH spot price.
When $\dd Y_t^\gam > 0$ an investor is minting new USDe and the target increases;
when $\dd Y_t^\gam < 0$ an investor is redeeming and the target decreases.
Investor participation is driven by the attractiveness of the carry trade:
when the basis $D_t^\gam$ is high (longs pay shorts a positive funding rate),
investors are incentivized to deposit collateral and mint USDe; when $D_t^\gam$
is low or negative, investors tend to redeem.
We capture this by modeling the evolution of $Z_t^\gam$ directly as
\begin{align}
\dd Z_t^\gam = (\nu + \del\,D_t^\gam)\,\dd t + \sig\,\dd B_t,
\label{eq:dZ}
\end{align}
where $\nu \geq 0$ is a background inflow rate, $\del > 0$ governs the
sensitivity of investor flows to the current funding rate, and $\sig > 0$
is the net-flow volatility.

\begin{remark}
Although the drift of $Z_t^\gam$ in \eqref{eq:dZ} depends on $D_t^\gam$, and
$D_t^\gam$ is itself influenced by the control $\gam$ through
\eqref{eq:dD}--\eqref{eq:dN}, we treat $Z_t^\gam$ as an \emph{exogenous input}
to the protocol's optimization problem.
This reflects the fact that $Z_t^\gam$ is determined by investor behavior ---
specifically, by the aggregate minting and redemption decisions of USDe holders
--- which the protocol takes as given rather than controls directly.
In this sense, $Z_t^\gam$ depends on $\gam$ only indirectly (through the realized
path of $D_t^\gam$), and the protocol optimizes over $\gam$ while observing
$Z_t^\gam$ as part of the state.
\end{remark}

\noindent
The \textit{net wealth} $X_t^\gam$ of the protocol evolves as in
\citet{lorig2026ethena}, Equation~(4):
\begin{align}
\dd X_t^\gam
  = \big[(q+\kappa)D_t^\gam - \kappa m + \kappa\beta N_t^\gam + r + \mu\gam_t\big]N_t^\gam\,\dd t
    - \lam\gam_t^2\,\dd t
    - c\,N_t^\gam\,\dd W_t,
\label{eq:dX}
\end{align}
where $q > 0$ is the funding rate coefficient, $r > 0$ is the staking yield,
and $\lam > 0$ is the total temporary impact coefficient.
As in \citet{lorig2026ethena}, \eqref{eq:dX} is obtained from
$\dd X_t^\gam = -N_t^\gam\,\dd D_t^\gam + (q D_t^\gam + r)N_t^\gam\,\dd t
- \lam\gam_t^2\,\dd t$: the protocol is long stETH and short the perpetual,
so it loses $N_t^\gam\,\dd D_t^\gam$ when the basis widens.
Because the basis drift \eqref{eq:dD} now contains the crowding term
$-\kappa\beta N_t^\gam$, the wealth drift contains the corresponding
mark-to-market gain $\kappa\beta (N_t^\gam)^2$ on the short perpetual leg,
in addition to the indirect effect of crowding through the realized path of
$D_t^\gam$.
\\[0.5em]
Introducing the shorthand $\Eb_{d,n,z} \, \cdot \, := \Eb[\,\cdot\,|\,D_0^\gam=d,\;N_0^\gam=n,\;Z_0^\gam=z]$,
the \textit{value function} $V$ is defined as
\begin{align}
V(d,n,z)
  &:= \sup_{\gam\in\Gc}\,
     \Eb_{d,n,z} \int_0^\infty \ee^{-\rho t} \Big(
         \dd X_t^\gam - \phi \cdot (N_t^\gam - Z_t^\gam)^2\,\dd t
     \Big) \\
	&=	\sup_{\gam\in\Gc}\,
     \Eb_{d,n,z} \int_0^\infty \ee^{-\rho t}\Big(
         \big[(q+\kappa)D_t^\gam - \kappa m + \kappa\beta N_t^\gam + r + \mu\gam_t\big]N_t^\gam
         - \lam\gam_t^2
         - \phi \cdot (N_t^\gam - Z_t^\gam)^2
     \Big)\dd t,
\label{eq:V}
\end{align}
where $\rho > 0$ is the discount rate, $\Gc$ is the class of admissible
controls, and $\phi \cdot (N_t^\gam - Z_t^\gam)^2$ is a \textit{tracking penalty}
that penalizes deviations of the actual position from the investor-mandated
target.
Failing to track $Z_t^\gam$ from below (under-investment, $N_t^\gam < Z_t^\gam$)
foregoes carry income; exceeding it (over-investment, $N_t^\gam > Z_t^\gam$)
introduces leverage relative to the collateral base.
Both directions of tracking error are penalized symmetrically by the quadratic
term.

%-----------------------------------------------------------------------------------
%       SECTION 3:  Explicit Solution
%-----------------------------------------------------------------------------------

\section{Explicit Solution}
\label{sec:solution}

By dynamic programming, the value function $V:\Rb^3\to\Rb$ satisfies the HJB
equation
\begin{align}
\rho\,V
  = \sup_{\gam\in\Rb}\Big\{
      &\big[(q+\kappa)d - \kappa m + \kappa\beta n + r + \mu\gam\big]n
      - \lam\gam^2 - \phi \cdot (n-z)^2 \notag\\
      &+ \big[-\kappa(d - m + \beta n) - \mu\gam\big]\d_d V
      + \gam\,\d_n V
      + (\nu + \del\,d)\,\d_z V \notag\\
      &+ \tfrac{c^2}{2}\,\d_{dd}V
      + \tfrac{\sig^2}{2}\,\d_{zz}V
      + \eta\,c\,\sig\,\d_{dz}V
  \Big\}.
\label{eq:HJB}
\end{align}
The first-order condition for $\gam$ gives the optimal feedback control
\begin{align}
\gam^*(d,n,z)
  = \frac{\mu n - \mu\,\d_d V(d,n,z) + \d_n V(d,n,z)}{2\lam}.
\label{eq:gstar-general}
\end{align}
Substituting \eqref{eq:gstar-general} into \eqref{eq:HJB} and writing
$\Phi := \mu n - \mu\,\d_d V + \d_n V = 2\lam\gam^*$, we obtain the reduced
HJB:
\begin{align}
\rho\,V
  &= \big[(q+\kappa)d - \kappa m + \kappa\beta n + r\big]n
    - \phi(n-z)^2
    + \frac{\Phi^2}{4\lam} \notag\\
  &\quad
    - \kappa(d - m + \beta n)\,\d_d V
    + (\nu + \del\,d)\,\d_z V \notag\\
  &\quad
    + \frac{c^2}{2}\,\d_{dd}V
    + \frac{\sig^2}{2}\,\d_{zz}V
    + \eta\,c\,\sig\,\d_{dz}V.
\label{eq:HJB-reduced}
\end{align}
We seek a solution of the form
\begin{align}
V(d,n,z)
  = \alpha_1 n^2 + \alpha_2 nd + \alpha_3 nz + \alpha_4 n
  + \alpha_5 d^2 + \alpha_6 dz + \alpha_7 d
  + \alpha_8 z^2 + \alpha_9 z + \alpha_{10},
\label{eq:ansatz}
\end{align}
with coefficients $\alpha_1,\ldots,\alpha_{10}\in\Rb$ to be determined.
The relevant partial derivatives are
\begin{align}
\d_d V &= \alpha_2 n + 2\alpha_5 d + \alpha_6 z + \alpha_7, &
\d_n V &= 2\alpha_1 n + \alpha_2 d + \alpha_3 z + \alpha_4, &
\d_{dd}V &= 2\alpha_5, \notag\\
\d_z V &= \alpha_3 n + \alpha_6 d + 2\alpha_8 z + \alpha_9, &
\d_{zz}V &= 2\alpha_8, &
\d_{dz}V &= \alpha_6.
\label{eq:partials}
\end{align}
The quantity $\Phi$ decomposes as
\begin{align}
\Phi(d,n,z)
  &= \underbrace{[\mu(1-\alpha_2)+2\alpha_1]}_{=:\,2\lam\gam_N}\,n
   + \underbrace{(\alpha_2-2\mu\alpha_5)}_{=:\,2\lam\gam_D}\,d
   + \underbrace{(\alpha_3-\mu\alpha_6)}_{=:\,2\lam\gam_Z}\,z
   + \underbrace{(\alpha_4-\mu\alpha_7)}_{=:\,2\lam\gam_0},
\label{eq:Phi}
\end{align}
giving the feedback coefficients
\begin{align}
\gam_N := \frac{\mu(1-\alpha_2)+2\alpha_1}{2\lam}, \quad
\gam_D := \frac{\alpha_2-2\mu\alpha_5}{2\lam}, \quad
\gam_Z := \frac{\alpha_3-\mu\alpha_6}{2\lam}, \quad
\gam_0 := \frac{\alpha_4-\mu\alpha_7}{2\lam},
\label{eq:fbcoeffs}
\end{align}
and the optimal control $\gam^*(d,n,z) = \gam_N n + \gam_D d + \gam_Z z + \gam_0$.

\begin{proposition}[Explicit Solution]
\label{prop:main}
Suppose $\rho > 0$, $\sig > 0$, $c > 0$, $\kappa > 0$, $\phi > 0$, $\mu > 0$,
$\lam > 0$, $\beta > 0$, $\del > 0$, $\nu \geq 0$, $r > 0$, $q > 0$, and
$\eta \in (-1,1)$.
Then the value function \eqref{eq:V} is given by the quadratic
\eqref{eq:ansatz} and the optimal control is
\begin{align}
\gam^*(D_t^{\gam^*}, N_t^{\gam^*}, Z_t^{\gam^*})
  = \gam_N N_t^{\gam^*} + \gam_D D_t^{\gam^*} + \gam_Z Z_t^{\gam^*} + \gam_0,
\label{eq:gstar}
\end{align}
where the feedback coefficients $\gam_N, \gam_D, \gam_Z, \gam_0$ are given by
\eqref{eq:fbcoeffs} and the coefficients $\alpha_1,\ldots,\alpha_{10}$ are
determined by the four-block cascade described in the proof below.
Specifically:
\begin{itemize}
  \item \emph{Block~I}: $\alpha_1$ is given by \eqref{eq:alpha1}; $\alpha_5$
    solves \eqref{eq:sys-d2} (explicitly, \eqref{eq:alpha5} when $\del = 0$);
    and $\alpha_2$ solves the fixed-point equation \eqref{eq:sys-nd}.
  \item \emph{Block~II}: $\alpha_3$ and $\alpha_6$ solve the $2\times2$
    linear system \eqref{eq:lin-nz}--\eqref{eq:lin-dz}, with explicit
    solution given by \eqref{eq:CZ}.
  \item \emph{Block~III}: $\alpha_4$, $\alpha_7$, and $\alpha_9$ solve the
    $3\times3$ linear system \eqref{eq:lin-n}--\eqref{eq:lin-d} and
    \eqref{eq:alpha9}.
  \item \emph{Block~IV}: $\alpha_8$ is given by \eqref{eq:alpha8}; $\alpha_{10}$
    is given by \eqref{eq:alpha10}.
\end{itemize}
\end{proposition}

\begin{proof}
Substitute \eqref{eq:ansatz}--\eqref{eq:partials} into the reduced HJB
\eqref{eq:HJB-reduced}, expand $\Phi^2/(4\lam)$ and
$\phi(n-z)^2 = \phi n^2 - 2\phi nz + \phi z^2$, and collect by monomial.
The crowding term $-\kappa\beta n\,\d_d V$ contributes
$-\kappa\beta\alpha_2\,n^2$, $-2\kappa\beta\alpha_5\,nd$,
$-\kappa\beta\alpha_6\,nz$, and $-\kappa\beta\alpha_7\,n$ to the respective
monomial equations.
The basis-driven flow term $\del\,d\,\d_z V$ contributes
$\del\alpha_6\,d^2$, $\del\alpha_3\,nd$, $2\del\alpha_8\,dz$,
and $\del\alpha_9\,d$ to the respective monomial equations.
The constant natural-inflow term $\nu\,\d_z V$ contributes
$\nu\alpha_3\,n$, $\nu\alpha_6\,d$, $2\nu\alpha_8\,z$, and $\nu\alpha_9$
to the $n$-, $d$-, $z$-, and constant-coefficient equations, respectively;
the quadratic coefficient equations are unaffected by~$\nu$.

\medskip
\noindent\heavytext{Block I: Quadratic block $(\alpha_1, \alpha_2, \alpha_5)$.}

\medskip
\noindent\textit{Coefficient of $n^2$:}
The $n^2$ terms arise from $-\phi n^2$, the mark-to-market term
$\kappa\beta n^2$ in the running reward, $\Phi^2/(4\lam) \ni \lam\gam_N^2 n^2$,
and the crowding contribution $-\kappa\beta\alpha_2 n^2$:
\begin{align}
\rho\alpha_1
  = -\phi + \kappa\beta(1 - \alpha_2) + \lam\gam_N^2.
\label{eq:sys-n2-raw}
\end{align}
Substituting $\gam_N = [\mu(1-\alpha_2)+2\alpha_1]/(2\lam)$ into
\eqref{eq:sys-n2-raw} and multiplying through by $4\lam$ gives the quadratic
in $\alpha_1$:
\begin{align}
4\alpha_1^2 + \big[4\mu(1-\alpha_2) - 4\lam\rho\big]\alpha_1
  + \mu^2(1-\alpha_2)^2 - 4\lam\big(\phi - \kappa\beta(1-\alpha_2)\big) = 0.
\label{eq:alpha1-quad}
\end{align}
Admissible root ($\alpha_1 < 0$, ensuring concavity in $n$):
\begin{align}
\alpha_1
  = \frac{[\lam\rho - \mu(1-\alpha_2)]
          - \sqrt{[\lam\rho - \mu(1-\alpha_2)]^2
                  + 4\lam\big(\phi - \kappa\beta(1-\alpha_2)\big) - \mu^2(1-\alpha_2)^2}}{2}.
\label{eq:alpha1}
\end{align}

\noindent\textit{Coefficient of $d^2$:}
The $d^2$ terms arise from $\Phi^2/(4\lam) \ni \lam\gam_D^2 d^2$,
$-\kappa(d-m)\d_d V \ni -2\kappa\alpha_5 d^2$,
and the flow term $\del\alpha_6 d^2$.
Writing $\kappa_* = \rho + 2\kappa$ and noting that $\del\alpha_6$ enters as
a coupling to Block~II, the $d^2$ equation is:
\begin{align}
\rho\alpha_5 + 2\kappa\alpha_5 - \del\alpha_6
  = \lam\gam_D^2
  = \frac{(\alpha_2 - 2\mu\alpha_5)^2}{4\lam}.
\label{eq:sys-d2}
\end{align}
Since $\alpha_6$ is determined in Block~II, \eqref{eq:sys-d2} and the
Block~II equations for $\alpha_3$, $\alpha_6$ must be solved simultaneously
as a coupled system.
In the special case $\del = 0$ (no flow feedback), \eqref{eq:sys-d2} decouples
and yields the quadratic
\begin{align}
4\mu^2\alpha_5^2 - (4\mu\alpha_2 + 4\lam\kappa_*)\alpha_5 + \alpha_2^2 = 0,
\label{eq:alpha5-quad}
\end{align}
with admissible root
\begin{align}
\alpha_5
  = \frac{(\mu\alpha_2 + \lam\kappa_*)
          - \sqrt{\lam\kappa_*(\lam\kappa_* + 2\mu\alpha_2)}}{2\mu^2}.
\label{eq:alpha5}
\end{align}
For $\del > 0$, the system \eqref{eq:sys-d2} together with
\eqref{eq:lin-nz}--\eqref{eq:lin-dz} below must be solved jointly; see
Remark~\ref{rem:coupling}.

\noindent\textit{Coefficient of $nd$:}
The $nd$ terms arise from $(q+\kappa)n\cdot d$, $\Phi^2/(4\lam) \ni
2\lam\gam_N\gam_D\,nd$, $-\kappa(d-m)\d_dV \ni -\kappa\alpha_2 nd$,
$-\kappa\beta n\,\d_d V \ni -2\kappa\beta\alpha_5\,nd$,
and the flow term $\del\alpha_3\,nd$:
\begin{align}
(\rho+\kappa)\alpha_2
  = (q+\kappa)
    + \frac{[\mu(1-\alpha_2)+2\alpha_1](\alpha_2-2\mu\alpha_5)}{2\lam}
    - 2\kappa\beta\alpha_5
    + \del\alpha_3.
\label{eq:sys-nd}
\end{align}
As $\alpha_3$ appears here, \eqref{eq:sys-nd} is coupled to Block~II; for
$\del = 0$ and $\beta = 0$ it reduces to the fixed-point equation of
\citet{lorig2026ethena}.

\medskip
\noindent\heavytext{Block II: Cross block $(\alpha_3, \alpha_6)$.}

\medskip
\noindent\textit{Coefficient of $nz$:}
The $nz$ terms arise from $+2\phi nz$ (tracking penalty), $\Phi^2/(4\lam) \ni
2\lam\gam_N\gam_Z\,nz$, and the crowding term $-\kappa\beta\alpha_6\,nz$:
\begin{align}
\rho\alpha_3 + \kappa\beta\alpha_6 - \gam_N(\alpha_3 - \mu\alpha_6) = 2\phi.
\label{eq:sys-nz}
\end{align}

\noindent\textit{Coefficient of $dz$:}
The $dz$ terms arise from $\Phi^2/(4\lam) \ni 2\lam\gam_D\gam_Z\,dz$,
$-\kappa(d-m)\d_d V \ni -\kappa\alpha_6\,dz$,
and the flow term $2\del\alpha_8\,dz$:
\begin{align}
(\rho+\kappa)\alpha_6 - \gam_D(\alpha_3 - \mu\alpha_6) - 2\del\alpha_8 = 0.
\label{eq:sys-dz}
\end{align}

\noindent
Writing $C_Z := \alpha_3 - \mu\alpha_6 = 2\lam\gam_Z$, equations
\eqref{eq:sys-nz}--\eqref{eq:sys-dz} give the $2\times2$ linear system
\begin{align}
(\rho - \gam_N)\alpha_3 + (\gam_N\mu + \kappa\beta)\alpha_6 &= 2\phi,
\label{eq:lin-nz}\\
-\gam_D\alpha_3 + (\rho+\kappa+\gam_D\mu)\alpha_6 &= 2\del\alpha_8.
\label{eq:lin-dz}
\end{align}
The right-hand side of \eqref{eq:lin-dz} involves $\alpha_8$, which is
determined in Block~IV; since Block~IV depends on $\gam_Z = C_Z/(2\lam)$ from
Block~II, the system has a mild circularity that is resolved by noting that
$\alpha_8$ appears linearly and can be expressed in closed form once the
Block~II system is solved with $\alpha_8$ treated as a parameter.
See Remark~\ref{rem:coupling} for the joint solution procedure.
\\[0.5em]
Applying Cramer's rule to \eqref{eq:lin-nz}--\eqref{eq:lin-dz} with
determinant
\begin{align}
\Del_{II}
  := (\rho - \gam_N)(\rho+\kappa+\gam_D\mu) + \gam_D(\gam_N\mu + \kappa\beta),
\label{eq:Det-II}
\end{align}
one obtains $\alpha_3$ and $\alpha_6$ separately and then forms
$C_Z = \alpha_3 - \mu\alpha_6$:
\begin{align}
C_Z
  = \frac{2\phi(\rho+\kappa) - 2\del\alpha_8(\mu\rho+\kappa\beta)}
         {\Del_{II}},
\label{eq:CZ}
\end{align}
so $\gam_Z = C_Z/(2\lam)$, and then
$\alpha_6 = (\gam_D C_Z + 2\del\alpha_8)/(\rho+\kappa)$
from \eqref{eq:lin-dz} and $\alpha_3 = C_Z + \mu\alpha_6$.

\medskip
\noindent\heavytext{Block III: Affine block $(\alpha_4, \alpha_7, \alpha_9)$.}

\medskip
\noindent\textit{Coefficients of $n$ and $d$:}
Writing $C_0 := \alpha_4 - \mu\alpha_7 = 2\lam\gam_0$, collecting the
$n$-coefficient (which gains $-\kappa\beta\alpha_7\,n$ from the crowding term
and $\nu\alpha_3\,n$ from the natural-inflow term) and the $d$-coefficient
(which gains $\del\alpha_9\,d$ from the basis-driven flow term and
$\nu\alpha_6\,d$ from the natural-inflow term):
\begin{align}
\rho\alpha_4 + \kappa\beta\alpha_7 - \gam_N C_0 &= r + \kappa m(\alpha_2 - 1) + \nu\alpha_3,
\label{eq:lin-n}\\
(\rho+\kappa)\alpha_7 - \gam_D C_0 - \del\alpha_9 - \nu\alpha_6 &= 2\kappa m\alpha_5.
\label{eq:lin-d}
\end{align}
Equations \eqref{eq:lin-n}--\eqref{eq:lin-d} together with the $z$-coefficient
equation below form a $3\times3$ linear system for $(\alpha_4, \alpha_7, \alpha_9)$.

\noindent\textit{Coefficient of $z$:}
The $z$-terms come from $\kappa m\,\d_d V \ni \kappa m\alpha_6\,z$ and
$\Phi^2/(4\lam) \ni 2\lam\gam_Z\gam_0\,z = C_Z C_0/(2\lam)\cdot z$.
The flow term $\del\,d\,\d_z V$ does not contribute a pure $z$-monomial.
The natural-inflow term $\nu\,\d_z V \ni 2\nu\alpha_8\,z$ contributes
$2\nu\alpha_8$.
Hence:
\begin{align}
\rho\alpha_9 = \kappa m\alpha_6 + \frac{C_Z C_0}{2\lam} + 2\nu\alpha_8.
\label{eq:alpha9}
\end{align}

\medskip
\noindent\heavytext{Block IV: Scalar block $(\alpha_8, \alpha_{10})$.}

\medskip
\noindent\textit{Coefficient of $z^2$:}
The $z^2$ terms arise from $-\phi z^2$ and $\Phi^2/(4\lam) \ni \lam\gam_Z^2 z^2$;
the term $\frac{\sig^2}{2}\d_{zz}V = \sig^2\alpha_8$ is constant and enters
\eqref{eq:alpha10}:
\begin{align}
\rho\alpha_8 = -\phi + \frac{C_Z^2}{4\lam}.
\label{eq:alpha8}
\end{align}

\noindent\textit{Constant term:}
The natural-inflow term contributes $\nu\alpha_9$ to the constant equation:
\begin{align}
\rho\alpha_{10}
  = \kappa m\alpha_7 + \lam\gam_0^2 + c^2\alpha_5
    + \sig^2\alpha_8 + \eta\,c\,\sig\,\alpha_6 + \nu\alpha_9.
\label{eq:alpha10}
\end{align}
This completes the determination of all ten coefficients.
\end{proof}

\begin{remark}[Joint solution of the coupled system]
\label{rem:coupling}
When $\del > 0$ and $\beta > 0$, the blocks are coupled as follows.
Block~I (specifically the $nd$ equation \eqref{eq:sys-nd}) depends on
$\alpha_3$ from Block~II.
Block~II (specifically \eqref{eq:lin-dz}) depends on $\alpha_8$ from
Block~IV.
Block~IV (equation \eqref{eq:alpha8}) depends on $\gam_Z = C_Z/(2\lam)$
from Block~II, and $C_Z$ itself depends on $\alpha_8$ through \eqref{eq:CZ}.
Consequently, substituting \eqref{eq:CZ} into \eqref{eq:alpha8} yields a
quadratic equation in $\alpha_8$, not a linear one; the system is therefore
nonlinear in $(\alpha_3, \alpha_6, \alpha_8)$ when $\del > 0$.
In practice one solves the coupled system numerically: substitute
\eqref{eq:CZ} into \eqref{eq:alpha8} to obtain a scalar quadratic in $\alpha_8$
(with coefficients depending on the Block~I quantities and on $\Del_{II}$),
select the admissible root, and recover $\alpha_3$ and $\alpha_6$ from the
Block~II formulas.
In the special case $\del = 0$, $C_Z$ is independent of $\alpha_8$ and the
system is linear; the blocks decouple completely.
The parameter $\nu$ enters only the linear-coefficient equations
(Block~III) and the constant equation \eqref{eq:alpha10}, and does not alter the structure of the quadratic
block; in particular, the feedback coefficients $\gam_N$, $\gam_D$, and $\gam_Z$
are independent of $\nu$, while $\gam_0$ depends on $\nu$ through $\alpha_4$
and $\alpha_7$.
\end{remark}

\begin{remark}[Hierarchical cascade]
\label{rem:cascade}
When $\del = 0$, the four-block structure is strictly hierarchical:
Block~I $(\alpha_1, \alpha_2, \alpha_5)$ is solved first via scalar fixed-point
iteration; Block~II $(\alpha_3, \alpha_6)$ requires solving the $2\times2$
linear system \eqref{eq:lin-nz}--\eqref{eq:lin-dz} with $\alpha_8 = 0$ on the
right-hand side; $\alpha_8$ then follows from \eqref{eq:alpha8};
Block~III $(\alpha_4, \alpha_7, \alpha_9)$ is a linear system once
Blocks~I and~II and $\alpha_8$ are known; and $\alpha_{10}$ follows directly.
For $\del > 0$ the hierarchy is augmented as described in
Remark~\ref{rem:coupling}.
\end{remark}

%-----------------------------------------------------------------------------------
%       SECTION 4:  Economic Implications
%-----------------------------------------------------------------------------------

\section{Economic Implications}
\label{sec:discussion}

It is instructive to regroup the optimal control \eqref{eq:gstar} as
\begin{align}
\gam_t^*
  = \gam_0
  + \widetilde{\gam}_N N_t^{\gam^*}
  + \gam_D D_t^{\gam^*}
  + \gam_Z (Z_t^{\gam^*} - N_t^{\gam^*}),
\label{eq:gstar-regrouped}
\end{align}
where $\widetilde{\gam}_N := \gam_N + \gam_Z$.
The four terms have sharp economic interpretations:
$\gam_0$ is a baseline accumulation rate;
$\gam_D D_t^{\gam^*}$ accelerates accumulation when the funding rate is high;
$\gam_Z(Z_t^{\gam^*} - N_t^{\gam^*})$ is a tracking-error correction that pushes the
actual position toward the investor-mandated target; and
$\widetilde{\gam}_N N_t^{\gam^*}$ is what remains of the inventory brake
once the tracking term is accounted for.
Because $\gam_Z > 0$ nearly offsets $\gam_N < 0$, this residual is close to
zero (under the parameters of Section~\ref{sec:numerical},
$\widetilde{\gam}_N \approx 0.002$), so the position is anchored by the
target $Z_t^{\gam^*}$ rather than by its own level.

\paragraph{Crowding and the natural capacity limit.}
The crowding parameter $\beta$ enters the $n^2$ coefficient equation
\eqref{eq:alpha1-quad} through the term $4\lam\kappa\beta(1-\alpha_2)$,
which combines the mark-to-market gain $\kappa\beta n^2$ on the short
perpetual leg with the term $-\kappa\beta\alpha_2 n^2$ arising from the
crowding drift acting on the $nd$ component of the value function.
The compression of funding income acts through the coupling between $n$ and
$d$, namely the term $-2\kappa\beta\alpha_5$ in \eqref{eq:sys-nd}.
In the mean-field steady state, the expected basis when the protocol holds
position $N$ is approximately $m - \beta N$, and the instantaneous funding
income $qDN$ is approximately $q(m-\beta N)N$ (at this basis level the
$\kappa$ terms in \eqref{eq:dX} cancel).
This is maximized at $N = m/(2\beta)$ and equals zero at $N = m/\beta$: the
protocol earns no net funding income beyond this natural capacity.
For $\beta \to 0$ the capacity is infinite, recovering the uncrowded model;
for larger $\beta$ the optimal scale is smaller.

\paragraph{Funding-rate-driven investor flows.}
The parameter $\del > 0$ couples the target dynamics to the basis.
When $D_t^{\gam^*}$ is high, the drift $\del D_t^{\gam^*} > 0$ increases $Z_t^{\gam^*}$,
expanding the target the protocol must track.
This creates a \textit{positive feedback loop}: a high basis attracts
investors (raising $Z_t^{\gam^*}$), which induces the protocol to accumulate more
(raising $N_t^{\gam^*}$), which via the crowding effect $-\beta N_t^{\gam^*}$ compresses
the basis, moderating the inflow.
The parameter $\del$ governs the strength of this loop; larger $\del$ leads to
more volatile target paths and a stronger coupling between basis dynamics and
protocol scale.

\paragraph{Target-tracking feedback coefficient.}
The coefficient $\gam_Z > 0$ governs how aggressively the protocol responds to
the tracking error $E_t^{\gam^*} := N_t^{\gam^*} - Z_t^{\gam^*}$.
From \eqref{eq:CZ}, $\gam_Z = C_Z/(2\lam)$, with $C_Z$ increasing in the
tracking penalty $\phi$ and decreasing in the temporary impact $\lam$.
When investors deposit (increasing $Z_t^{\gam^*}$), the protocol accelerates
accumulation; when they redeem (decreasing $Z_t^{\gam^*}$), the protocol reduces its
position.

\paragraph{Tracking error in steady state.}
Under the optimal control \eqref{eq:gstar-regrouped}, the tracking error
$E_t^{\gam^*} = N_t^{\gam^*} - Z_t^{\gam^*}$ evolves as
\begin{align}
\dd E_t^{\gam^*}
  = \big[\gam_N E_t^{\gam^*}
         + \widetilde{\gam}_N Z_t^{\gam^*}
         + (\gam_D - \del) D_t^{\gam^*}
         + \gam_0 - \nu\big]\dd t
    - \sig\,\dd B_t.
\end{align}
The tracking error is mean-reverting at rate $-\gam_N > 0$: the $\gam_Z$
component of the control cancels between the $\widetilde{\gam}_N N_t^{\gam^*}$ and
$-\gam_Z E_t^{\gam^*}$ terms, leaving $\gam_N$ as the net restoring force.
The stationary variance of $E_t^{\gam^*}$ (conditional on $Z$ and
$D^{\gam^*}$ held fixed) is $\sig^2/(2|\gam_N|)$.

\paragraph{Closed-loop equilibrium and bounds on position size.}
With a natural drift $\nu > 0$ in the target dynamics \eqref{eq:dZ}, the
closed feedback loop admits a unique deterministic equilibrium
$(D^*, N^*, Z^*)$ for the mean dynamics.
Setting $\Eb[\dd D^{\gam^*}] = \Eb[\dd N^{\gam^*}] = \Eb[\dd Z^{\gam^*}] = 0$ yields three
simultaneous conditions.
The collateral condition $\Eb[\dd Z^{\gam^*}] = 0$ gives
\begin{equation}
  \label{eq:Dstar}
  D^* = -\frac{\nu}{\del}.
\end{equation}
The position-size condition $\Eb[\dd N^{\gam^*}] = 0$, together with
$\gam^*(D^*, N^*, Z^*) = 0$, gives
\begin{equation}
  \label{eq:Zstar}
  Z^* = -\frac{\gam_N N^* + \gam_D D^* + \gam_0}{\gam_Z}.
\end{equation}
Substituting \eqref{eq:Dstar} and \eqref{eq:Zstar} into the basis condition
$\Eb[\dd D^{\gam^*}] = 0$, the $\gam_Z N^*$ and $\gam_N N^*$ contributions cancel
exactly, leaving
\begin{equation}
  \label{eq:Nstar}
  N^* = \frac{m + \nu/\del}{\beta}.
\end{equation}
The equilibrium position size $N^*$ has a natural interpretation.
The numerator $m + \nu/\del$ is the effective long-run basis level: the
background basis $m$ augmented by the contribution $\nu/\del$ from the
natural target drift.
Dividing by the crowding sensitivity $\beta$ gives the scale at which the
crowded equilibrium basis $m - \beta N^* = -\nu/\del = D^*$ equals the
flow-equilibrium level~\eqref{eq:Dstar}, so the system is self-consistent.
\\[0.5em]
Two natural scales locate the position.
A reference scale for profitable operation is the \emph{no-carry threshold}
$N_{\max} = m/\beta$: when $\nu = 0$ this coincides with $N^*$, and for
$\nu > 0$ it satisfies $N^* > N_{\max}$ because the natural inflow sustains
the target beyond the point of zero unforced carry.
A lower bound is the starting position $N_0$; the controller drives the
protocol toward $N^*$ from below when $N_0 < N^*$.
Fluctuations around $N^*$ are Gaussian in the stationary regime, with the
standard deviation $\sigma_N$ computed in Section~\ref{sec:stationary}; they
are dominated by the slow common motion of $N$ and $Z$, while the tracking
error $N - Z$ stays small.
\\[0.5em]
Under the numerical parameters in Table~\ref{tab:params} (with $\nu = 1$),
the equilibrium is $N^* = (m + \nu/\del)/\beta = 40{,}200$,
far above the position levels reached over the simulated horizon, so the sample paths in
Section~\ref{sec:numerical} capture the protocol in its growth phase
rather than near stationarity.
The implied equilibrium basis $D^* = -\nu/\del = -2$ lies far below $m$;
the parameters are chosen to illustrate the mechanics of the closed loop
rather than calibrated, and a smaller $\nu$ would place $D^*$ closer to $m$.

%-----------------------------------------------------------------------------------
%       SECTION 5:  Numerical Experiments
%-----------------------------------------------------------------------------------

\begin{table}[h]
\centering
\begin{tabular}{clcl}
\hline
Parameter & Description & & Value \\
\hline
$\rho$  & Discount rate                          & & $0.05$ \\
$\kappa$& Basis mean-reversion speed             & & $2.0$ \\
$m$     & Uncrowded long-run basis level         & & $0.01$ \\
$c$     & Basis volatility                       & & $0.02$ \\
$q$     & Funding-rate coefficient               & & $1.0$ \\
$r$     & Staking yield                          & & $0.04$ \\
$\mu$   & Permanent impact coefficient           & & $10^{-4}$ \\
$\lam$  & Temporary impact coefficient           & & $5 \times 10^{-4}$ \\
$\phi$  & Tracking penalty coefficient           & & $0.1$ \\
$\beta$ & Crowding coefficient                   & & $5 \times 10^{-5}$ \\
$\nu$   & Natural drift of target position       & & $1.0$ \\
$\del$  & Flow-feedback sensitivity              & & $0.5$ \\
$\sig$  & Target-position volatility             & & $5.0$ \\
$\eta$  & Correlation $(W, B)$                   & & $0.0$ \\
\hline
\end{tabular}
\caption{Parameter values used in the numerical experiments.}
\label{tab:params}
\end{table}

\section{Numerical Experiments}
\label{sec:numerical}
\begin{figure}[h]
\centering
\begin{tabular}{ccc}
\includegraphics[width=0.3\textwidth]{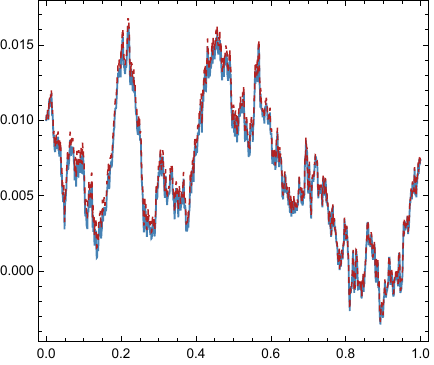}&
\includegraphics[width=0.3\textwidth]{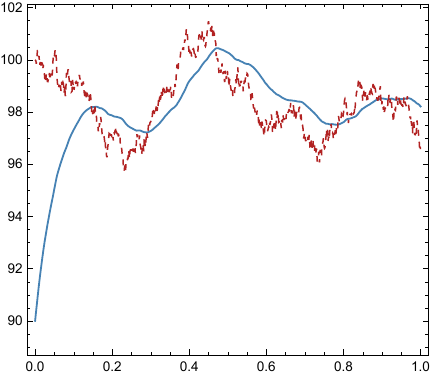}&
\includegraphics[width=0.3\textwidth]{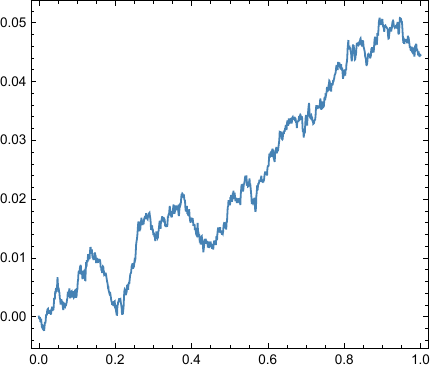}\\
$D_t^{\gam^*}$ and $D_t^0$ & $N_t^{\gam^*}$ and $Z_t^{\gam^*}$ & $X_t^{\gam^*} / (S N_t^{\gam^*})$
\end{tabular}
\caption{Simulated sample paths over $t \in [0,1]$.
Left: controlled basis $D_t^{\gam^*}$ (solid blue) and uncontrolled basis
$D_t^0$ (dashed red).
Center: actual position $N_t^{\gam^*}$ (solid blue) and target position $Z_t^{\gam^*}$
(dashed red).
Right: normalized P\&L $X_t^{\gam^*}/(S N_t^{\gam^*})$ (solid blue), where
$S = 1$ is the (fixed) ETH price; in practice $S$ would fluctuate
independently of the protocol's control problem.}
\label{fig:samplepaths}
\end{figure}

We illustrate the model by simulating a single sample path of the
state process $(D_t^{\gam^*}, N_t^{\gam^*}, Z_t^{\gam^*}, X_t^{\gam^*})$ under the optimal
control.
The parameter values are collected in Table~\ref{tab:params}.
\\[0.5em]
The initial state is $(D_0^{\gam^*}, N_0^{\gam^*}, Z_0^{\gam^*}, X_0^{\gam^*}) = (0.01, 90, 100, 0)$,
so the protocol begins slightly under-invested
($N_0^{\gam^*} = 90 < Z_0^{\gam^*} = 100$) with the basis at its uncrowded long-run level $m$.
The coefficient system is solved numerically as described in
Remark~\ref{rem:coupling}: all ten coefficient equations, including the
nonlinear equation for $\alpha_8$, are solved jointly by a Newton-type method.
The resulting optimal-control coefficients are
\begin{align*}
  \gam_N \approx -14.11, \quad
  \gam_D \approx 185.90, \quad
  \gam_Z \approx 14.11, \quad
  \gam_0 \approx 2.67.
\end{align*}
The sample path is generated by Euler--Maruyama discretization with
$\Delta t = 10^{-3}$ over the horizon $[0, 1]$.
The shocks $\Delta W_t$ and $\Delta B_t$ are drawn independently (since
$\eta = 0$).
A companion uncontrolled basis path $D_t^0$ is simulated along the same
Brownian path $W$ using the zero-control drift
$-\kappa(D_t^0 - m + \beta N_t^{\gam^*})$; note that the crowding term retains
its dependence on the controlled position $N_t^{\gam^*}$.
\\[0.5em]
Several features of Figure~\ref{fig:samplepaths} deserve comment.
The left panel shows that the controlled basis $D_t^{\gam^*}$ and the
uncontrolled counterpart $D_t^0$ are nearly indistinguishable, both
fluctuating around the crowded long-run level
$m - \beta N_t^{\gam^*} \approx 0.0055$.
The large positive coefficient $\gam_D \approx 185.90$ means the protocol
accelerates accumulation when the basis rises, and the resulting permanent
impact $-\mu\gam_t$ pushes $D_t^{\gam^*}$ back down; however,
$\mu\gam_D \approx 0.019$ is small relative to $\kappa = 2$, so this
dampening is slight.
Because $\beta$ is small ($5 \times 10^{-5}$), the crowded equilibrium
remains positive throughout the horizon, so the protocol earns positive
funding-rate carry.
\\[0.5em]
The center panel shows that $N_t^{\gam^*}$ tracks $Z_t^{\gam^*}$ closely throughout the
horizon despite substantial diffusive fluctuations in $Z_t^{\gam^*}$.
The initial gap of ten units is eliminated rapidly: the positive intercept
$\gam_0 \approx 2.67$ and the positive tracking coefficient
$\gam_Z \approx 14.11$ combine to push the protocol toward full investment
whenever it falls short.
The $\gam_D$ term also means the protocol partially anticipates upward
drift in $Z_t^{\gam^*}$: when $D_t^{\gam^*} > 0$ and $\del > 0$, the target $Z_t^{\gam^*}$
tends to drift upward (investors are attracted by a positive funding rate),
and the controller preemptively increases $N_t^{\gam^*}$.
\\[0.5em]
The right panel plots the normalized P\&L $X_t^{\gam^*} / (S N_t^{\gam^*})$ with
$S = 1$, which is dimensionless and measures cumulative protocol earnings
per unit of ETH held.
We fix $S$ to avoid introducing ETH price fluctuations that are independent
of the control problem and would obscure the protocol's performance.
The ratio drifts steadily upward from zero: the primary income sources are
the staking yield $r$, the funding-rate carry $(q + \kappa) D_t^{\gam^*}$,
and the mark-to-market gain $\kappa\beta N_t^{\gam^*}$ from crowding,
while the temporary-impact cost $\lam \gam_t^2 / N_t^{\gam^*}$ remains small
relative to these income streams.
In 100 independent replications, $X_T^{\gam^*} / (S N_T^{\gam^*})$ is positive in
every path, with mean approximately $0.046$ and standard deviation
approximately $0.008$.

%-----------------------------------------------------------------------------------
%       SECTION 5.2: Stationary Distribution
%-----------------------------------------------------------------------------------

\subsection{Stationary distribution of the closed-loop system}
\label{sec:stationary}
\begin{figure}[h]
\centering
\begin{tabular}{ccc}
\includegraphics[width=0.3\textwidth]{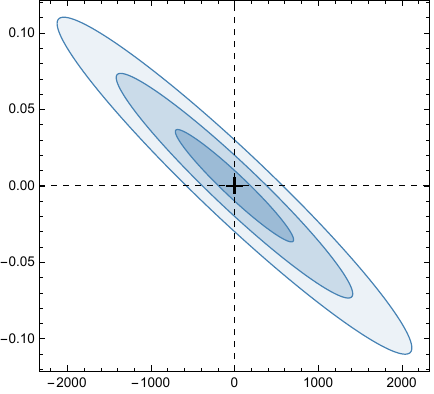}&
\includegraphics[width=0.3\textwidth]{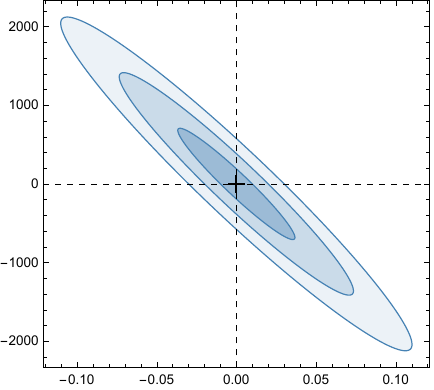}&
\includegraphics[width=0.3\textwidth]{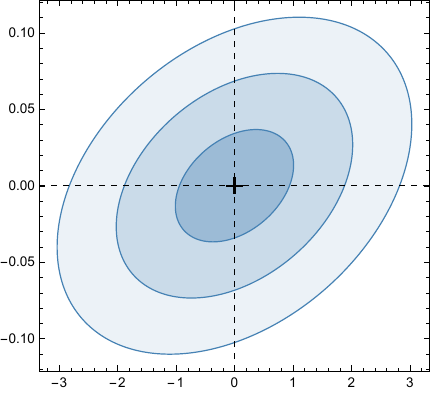}\\
$(N - N^*,\; D - D^*)$ & $(D - D^*,\; Z - Z^*)$ & $(E - E^*,\; D - D^*)$
\end{tabular}
\caption{Stationary joint densities of the closed-loop system
$(N_t^{\gam^*}, D_t^{\gam^*}, Z_t^{\gam^*})$ centered at equilibrium $(N^*, D^*, Z^*)$,
with $E^* := N^* - Z^*$.
Shaded regions show $1\sigma$, $2\sigma$, and $3\sigma$ probability ellipses;
the cross marks the mean.
Left: position size $N$ versus basis $D$; the strong negative correlation
($\text{Corr} \approx -0.962$) reflects the crowding mechanism --- high basis levels
are associated with reduced position size.
Center: basis $D$ versus target $Z$; the same negative correlation arises
because investors increase their target when the basis is high, driving
the protocol to accumulate, which compresses the basis.
Right: tracking error $E = N - Z$ versus basis $D$
($\text{Corr} \approx 0.36$, $\sigma_E \approx 1.01$); the tight distribution
of $E$ confirms that optimal tracking holds the position close to the
investor-mandated target at all times.}
\label{fig:equil_density}
\end{figure}

Because the closed-loop SDE for deviations
$(\Nh_t, \Dh_t, \Zh_t) := (N_t^{\gam^*} - N^*, D_t^{\gam^*} - D^*, Z_t^{\gam^*} - Z^*)$
is linear with additive Gaussian noise, the stationary distribution is
multivariate Gaussian.
Specifically, under the optimal control \eqref{eq:gstar} the joint deviation
process satisfies
\begin{equation}
\label{eq:cl-sde}
  \dd \begin{pmatrix} \Nh_t \\ \Dh_t \\ \Zh_t \end{pmatrix}
  = A \begin{pmatrix} \Nh_t \\ \Dh_t \\ \Zh_t \end{pmatrix} \dd t
  + C\, \dd\begin{pmatrix} W_t \\ B_t \end{pmatrix},
\end{equation}
where the drift matrix and noise matrix are
\begin{equation}
\label{eq:A-C}
  A =
  \begin{pmatrix}
    \gam_N          & \gam_D             & \gam_Z    \\
    -(\kappa\beta + \mu\gam_N) & -(\kappa + \mu\gam_D) & -\mu\gam_Z \\
    0               & \del               & 0
  \end{pmatrix},
  \qquad
  C =
  \begin{pmatrix} 0 & 0 \\ c & 0 \\ 0 & \sig \end{pmatrix}.
\end{equation}
The eigenvalues of $A$ under the numerical parameters of Table~\ref{tab:params}
are approximately $-14.13$, $-2.00$, and $-2.5\times 10^{-5}$, confirming
asymptotic stability and the existence of a unique stationary distribution.
(The near-zero eigenvalue reflects the slow dynamics of the direction in which
$Z$ and $N$ move nearly in tandem; the associated time-scale is roughly $40{,}000$
time units, far beyond the simulation horizon.)
\\[0.5em]
The stationary covariance matrix $\Sigma$ satisfies the continuous Lyapunov
equation
\begin{equation}
\label{eq:lyapunov}
  A\Sigma + \Sigma A^\top + CC^\top = 0.
\end{equation}
(Here $\eta = 0$; for $\eta \neq 0$, $CC^\top$ is replaced by $C R C^\top$ with
$R = \begin{pmatrix} 1 & \eta \\ \eta & 1 \end{pmatrix}$.)
Solving \eqref{eq:lyapunov} numerically yields
\begin{align*}
  \sigma_N &:= \sqrt{\Sigma_{NN}} \approx 706.93, \qquad
  \sigma_D  := \sqrt{\Sigma_{DD}} \approx 0.0367, \qquad
  \sigma_Z  := \sqrt{\Sigma_{ZZ}} \approx 707.28,
\end{align*}
with correlations
\begin{align*}
  \text{Corr}(N,D) \approx -0.962, \qquad
  \text{Corr}(D,Z) \approx -0.962, \qquad
  \text{Corr}(N,Z) \approx 0.9999991.
\end{align*}
The near-perfect correlation of $N$ and $Z$ means that the tracking error
$E_t^{\gam^*} := N_t^{\gam^*} - Z_t^{\gam^*}$ has a stationary standard deviation of only
$\sigma_E \approx 1.01$, much smaller than either $\sigma_N$ or $\sigma_Z$.
\\[0.5em]
Figure~\ref{fig:equil_density} displays the three informative two-dimensional
marginals of the stationary distribution.
Because $\text{Corr}(N,Z) \approx 1$, the $(N,Z)$ joint density collapses
onto a line and is not plotted; instead the rightmost panel shows the
$(E,D)$ marginal, which characterizes how the tracking error covaries with
the funding rate.
All contours are computed from the Mahalanobis distance
$\mathbf{x}^\top \Sigma_{\rm sub}^{-1} \mathbf{x}$ (using the Moore--Penrose
pseudo-inverse for near-singular sub-matrices), and the three shaded regions
correspond to the $1\sigma$, $2\sigma$, and $3\sigma$ ellipses.
\\[0.5em]
Several features of Figure~\ref{fig:equil_density} deserve comment.
First, the strong negative correlation between the basis and both $N$ and $Z$
reflects crowding along the slow direction: when $N$ (and with it $Z$) sits
above its equilibrium level, the crowding term $-\beta N_t^{\gam^*}$ holds the
basis below $D^*$, and conversely.
Along this direction $D - D^* \approx -\beta(N - N^*)$, and indeed
$\beta\sigma_N \approx 0.035$ is close to $\sigma_D \approx 0.037$.
Second, the right panel confirms that the tracking error is the ``quiet''
direction of the joint distribution: $\sigma_E \approx 1.01$ is
about $1/700$ of $\sigma_N \approx 706.93$, so the protocol tracks the
investor-mandated target to within a few units even under the large
diffusive shocks ($\sigma = 5.0$) in the target process.
Third, the near-zero eigenvalue of $A$ implies that the \emph{level} of
$(N, Z)$ fluctuates on a much longer time-scale than the tracking error
and the basis; in practice the sample paths in Figure~\ref{fig:samplepaths}
capture the system during its slow transient approach to stationarity,
not in the stationary regime itself.

%-----------------------------------------------------------------------------------
%       SECTION 6:  Conclusion
%-----------------------------------------------------------------------------------

\section{Conclusion}
\label{sec:conclusion}

This paper extends the delta-neutral carry framework of
\citet{lorig2026ethena} in two directions that reflect the operating
constraints of the Ethena protocol.
First, a crowding effect makes the long-run basis level $m - \beta N_t^\gam$
decreasing in the protocol's own position, so that a larger short position
compresses the funding income it earns.
Second, a tracking obligation requires the protocol to keep its position
$N_t^\gam$ close to a target $Z_t^\gam = Y_t^\gam/S_t^\gam$ set by investor
minting and redemption, where the target itself drifts upward when the
funding rate is high.
Both features preserve the linear-quadratic structure of the problem, and the
resulting three-dimensional HJB equation admits a quadratic value function
whose ten coefficients are determined by a four-block cascade.
\\[0.5em]
The optimal trading rate is linear in the state,
$\gam^* = \gam_N N + \gam_D D + \gam_Z Z + \gam_0$, and each term has a direct
economic reading: a baseline accumulation rate, a basis-chasing component, an
inventory brake, and a tracking-error correction.
When $\del = 0$ the cascade is strictly hierarchical and every coefficient is
available in closed form.
When $\del > 0$ the flow feedback couples Blocks~I, II and~IV through a
scalar quadratic in $\alpha_8$, which is easily solved numerically.
The crowding parameter enters the quadratic block directly and so alters all
four feedback coefficients, while the background inflow $\nu$ affects only
the intercept $\gam_0$.
\\[0.5em]
Two economic conclusions emerge.
The interaction between crowding and flow feedback imposes a natural capacity
on the protocol: in the closed-loop mean dynamics the position settles at
$N^* = (m + \nu/\del)/\beta$, at which the crowded basis equals the level
$D^* = -\nu/\del$ that halts net investor flows.
This capacity is finite for every $\beta > 0$ and becomes unbounded as
$\beta \to 0$, recovering the uncrowded setting of \citet{lorig2026ethena}.
The optimal policy also tracks the investor-mandated target very closely.
Under the parameters of Table~\ref{tab:params}, the stationary standard
deviation of the tracking error $N - Z$ is more than two orders of magnitude
smaller than that of either $N$ or $Z$, so the protocol remains essentially
fully invested even when investor flows are highly volatile.
At the same time, the slowest eigenvalue of the closed-loop drift matrix is
close to zero, which means that the level of the position adjusts toward its
equilibrium only on a very long time scale.
\\[0.5em]
Several extensions merit further study.
Investor flows are treated here as exogenous to the protocol's optimization;
endogenizing them, for example as a game between the protocol and
yield-seeking investors, would capture the strategic interaction implicit in
the feedback term $\del D_t^\gam$.
The basis is modeled as an Ornstein--Uhlenbeck process with linear crowding,
and replacing it with dynamics that allow jumps, regime changes, or a
nonlinear dependence on position size would better reflect episodes of
abrupt funding-rate reversal.
The tracking penalty is symmetric, whereas the costs of under- and
over-investment are unlikely to be equal in practice, and an asymmetric or
constrained formulation would sacrifice the linear-quadratic structure but
may be tractable numerically.
Finally, calibrating the model to on-chain USDe supply data and to observed
perpetual funding rates would allow a quantitative assessment of how close the
protocol currently operates to its natural capacity.

\section*{Funding}
This research received no specific grant from any funding agency in the public, commercial, or not-for-profit sectors.

\section*{Conflict of Interest Statement}
The author declares no conflict of interest.

\section*{Data Availability Statement}
Data sharing is not applicable to this article as no new data were created or analyzed in this study.

%-----------------------------------------------------------------------------------
%       BIBLIOGRAPHY
%-----------------------------------------------------------------------------------

\bibliography{references-2}

@misc{ethena2024,
  title        = {Ethena Overview},
  author       = {{Ethena Labs}},
  year         = {2026},
  howpublished = {\url{https://docs.ethena.fi/}},
  note         = {Ethena protocol documentation. Accessed December 30, 2026}
}

@misc{ethena2026basis,
  title        = {Crypto Basis Trade},
  author       = {{Ethena Labs}},
  year         = {2026},
  howpublished = {\url{https://docs.ethena.fi/backing-assets/crypto-basis-trade}},
  note         = {Ethena protocol documentation. Accessed December 30, 2026}
}

@misc{theblock2024funding,
  title        = {{USDe} developer {E}thena raises new funding round at \$300 million valuation},
  author       = {{The Block}},
  year         = {2024},
  month        = feb,
  howpublished = {\url{https://www.theblock.co/post/277565/ethena-usde-stablecoin-funding-valuation-paypal-brevan-howard-others}},
  note         = {Published February 16, 2024. Accessed December 30, 2026}
}

@article{almgren2001optimal,
  title   = {Optimal execution of portfolio transactions},
  author  = {Almgren, Robert and Chriss, Neil},
  journal = {Journal of Risk},
  volume  = {3},
  number  = {2},
  pages   = {5--39},
  year    = {2001},
  doi     = {10.21314/JOR.2001.041}
}

@misc{theblock2024usde,
  title        = {Ethena's `synthetic dollar' {USDe} crosses \$3 billion supply
                  just four months after launch},
  author       = {{The Block}},
  year         = {2024},
  month        = jun,
  howpublished = {\url{https://www.theblock.co/post/298017/ethenas-synthetic-dollar-usde-crosses-3-billion-supply-just-four-months-after-launch}},
  note         = {Published June 1, 2024. Accessed December 2026}
}

@misc{theblock2025usde,
  title        = {Ethena's {USDe} jumps to third-largest stablecoin as market
                  cap surges 75\% to \$9.3 billion in past three weeks},
  author       = {{The Block}},
  year         = {2025},
  month        = aug,
  howpublished = {\url{https://www.theblock.co/post/365414/ethenas-usde-stablecoin-market-cap}},
  note         = {Published August 4, 2025. Accessed December 2026}
}

@misc{coingecko2026usde,
  title        = {Ethena {USDe} Price: {USDE/USD} Live Price Chart, Market Cap \& News Today},
  author       = {{CoinGecko}},
  year         = {2026},
  howpublished = {\url{https://www.coingecko.com/en/coins/ethena-usde}},
  note         = {Accessed December 30, 2026}
}

@article{lorig2026ethena,
  title   = {Optimal Control of the {E}thena Yield-Bearing Stablecoin},
  author  = {Lorig, Matthew},
  journal = {arXiv preprint arXiv:2605.11263},
  year    = {2026},
  url     = {https://doi.org/10.48550/arXiv.2605.11263}
}

%-----------------------------------------------------------------------------------
%       FIGURES
%-----------------------------------------------------------------------------------

\end{document}